\documentclass[sigconf,nonacm]{acmart}
\definecolor{tabnavy}{HTML}{1F3A5F}
\newcommand{\phd}[2]{\multicolumn{#1}{@{}l}{\textcolor{tabnavy}{\textbf{#2}}}}

\begin{document}

\title{Repeated Warnings, Divergent Responses: Protective Behavior, Trust, and Risk Perception in a Tornado Emergency Response}

\author{Jiuyi Xu}
\affiliation{
  \institution{Colorado School of Mines}
  \city{Golden}
  \state{Colorado}
  \country{USA}
}

\author{Tolulope Sanni}
\affiliation{
  \institution{California State University, Fresno}
  \city{Fresno}
  \state{California}
  \country{USA}
}

\author{Jinjia Guo}
\affiliation{
  \institution{University of Florida}
  \city{Gainesville}
  \state{Florida}
  \country{USA}
}

\author{Jiyoung Lee}
\affiliation{
  \institution{Sungkyunkwan University}
  \city{Seoul}
  \country{Republic of Korea}
}

\author{Wei Song}
\affiliation{
  \institution{University of Alabama}
  \city{Tuscaloosa}
  \state{Alabama}
  \country{USA}
}

\author{Eric Du}
\affiliation{
  \institution{University of Florida}
  \city{Gainesville}
  \state{Florida}
  \country{USA}
}

\author{Yangming Shi}
\affiliation{
  \institution{Colorado School of Mines}
  \city{Golden}
  \state{Colorado}
  \country{USA}
}

\renewcommand{\shortauthors}{Xu et al.}

\begin{abstract}
Emergency warning systems often deliver repeated warnings during natural hazard events, raising the concern that people habituate and respond less over time.
However, protective behavior and subjective responses may change differently across repeated warnings.
To investigate these changes, we conducted a VR-based tornado-warning study with 24 participants, each receiving 66 warning trials across three counterbalanced modality blocks.
We analyzed 1,337 non-tornado trials using human movement data and questionnaires.
Our results show that participants entered shelter earlier and spent more time in shelter in later blocks, although the probability of shelter entry did not increase reliably.
In contrast, trust declined during the first block, and fear and anxiety were lower after later blocks.
In addition, the subjective ratings given after one warning were related to sheltering on the following warning.
These findings show that behavioral and subjective responses can diverge in direction and timing, motivating their separate evaluation in repeated-warning systems.

\end{abstract}


\begin{teaserfigure}
  \includegraphics[width=\textwidth]{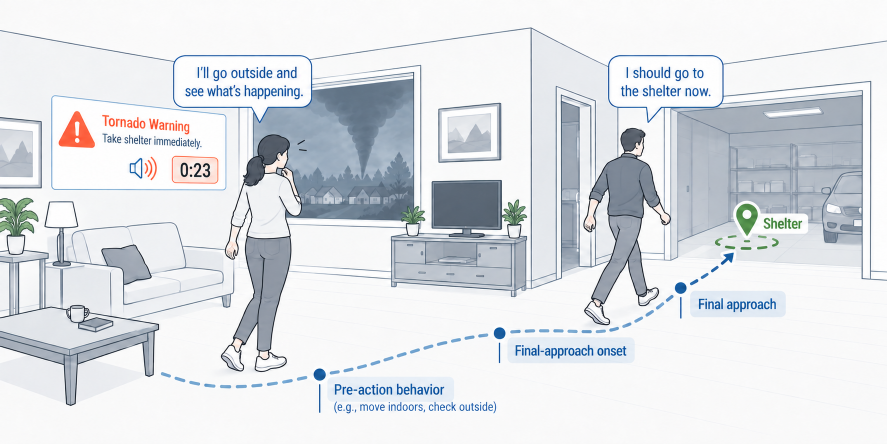}
  \caption{
  A warning response can appear as a single sheltering behavior, but continuous movement shows how it unfolds: participants may move through the house or go outdoors before the onset of a final approach and its execution to shelter entry.
  Separating these stages distinguishes changes in when protective movement begins from changes in how quickly it is completed.
  }
  \Description{
  Conceptual illustration of a participant responding to a tornado warning in a virtual house.
  A dashed trajectory shows movement from the living room toward a marked shelter in the garage.
  Before beginning the final approach, the participant moves through the environment and may go outdoors.
  A labeled point marks the onset of the final approach, a behavioral marker of when the final movement toward shelter began, followed by movement to shelter entry.
}
  \label{fig:teaser}
\end{teaserfigure}

\maketitle

\section{Introduction}
Repeated warnings are often expected to become less effective over time, known as the \emph{cry-wolf effect} \citep{breznitz2013cry,Dow01011998,simmons2009false}.
When repeated warnings do not match what actually happens, people may begin to trust them less or become less likely to respond.
In behavioral terms, such a decline is called \emph{habituation}, defined as a decrease in a response to a stimulus that is repeated without consequence, where the decrease cannot be attributed to sensory adaptation or fatigue \citep{rankin2009habituation,thompson2009habituation}.
However, prior studies do not consistently show that protective behavior declines with repeated warnings \citep{ripberger2015false,trainor2015tornadoes,leclerc2015cry}.
One possible explanation is that protective behavior, trust, and risk perception may change differently with repeated warnings.
Prior work has shown that habituation can vary across responses, stimuli, and individuals \citep{rankin2009habituation,thompson2009habituation,peeke2012habituation}.
Recent Human--Computer Interaction (HCI) work also found that reported trust and behavioral reliance can diverge under repeated exposure \citep{yang2024dice}.

However, it remains unclear how these different responses change across repeated emergency warnings during natural hazard events.
This is because existing studies rely on reported responses or on decisions in a forecasting task, and they do not follow the same people through many warnings while recording both what they do and what they report.
This gap is consequential because the cry-wolf account presupposes a relationship between subjective and behavioral responses: unconfirmed warnings are assumed to reduce trust, and reduced trust is assumed to weaken the response to subsequent warnings.
If this relationship holds, the response that a person reports after one warning should be related to that person's behavior on the following warning.
Therefore, examining this relationship tests an assumption that studies based on subjective responses leave untested, and it indicates the extent to which subjective responses can serve as a proxy for behavior in the evaluation of repeated warnings.

Another challenge is understanding how protective behavior unfolds over time.
People may reach shelter faster because they begin moving toward shelter earlier, complete the movement more quickly, or both.
For example, two people may reach shelter at the same time even if one starts moving earlier while the other waits longer and then moves more quickly.
Similarly, a weaker response to repeated warnings could appear as not sheltering, as starting later, or as moving more slowly.
Research on warning has also shown that people may seek more information or check their surroundings before taking protective action, a process often described as \emph{milling} \citep{drabek1999understanding,mileti1990communication,wood2018milling}.
This means that a person who does not reach shelter may still be actively responding to the warning rather than simply doing nothing.
However, these studies often focus on whether people take protective action and how long the complete response takes, making it difficult to observe when action begins, how quickly it is carried out, and what people do before or instead of reaching shelter \citep{kuligowski2013predicting,purser2001quantification}.

To fill these knowledge gaps, we conducted a virtual reality (VR) tornado-warning study with 24 participants.
Each participant received 66 sixty-second warning trials across three counterbalanced modality blocks using text, audio, or text with haptic feedback.
We varied the presentation because it is one of the few properties that a designer can change when the same warning must be issued repeatedly, and because changing the form of a repeated security alert slows habituation to it \citep{anderson2015polymorphic,vance2017we}.
Therefore, a presentation under which responses decline more slowly would be preferable for repeated warnings.
We recorded continuous head-position data to examine how participants moved before and during sheltering, and collected repeated ratings of perceived tornado likelihood, intention to shelter, and trust in the warning.
Block-level questionnaires also measured fear, anxiety, and other subjective responses.
In this experiment, habituation would appear as a decline in a response as warnings that were not followed by a tornado accumulated within a block and across the three blocks.
Repeated trials may also make participants more familiar with the environment and the protective action itself, so changes in behavior may reflect both warning exposure and task practice \citep{shi2021spatial,jongbloed2024immersive}.
Specifically, we formulate four research questions about the warnings that were not followed by a tornado:
\begin{itemize}
\item \textbf{RQ1.} Does sheltering behavior decline across repeated warnings?

\item \textbf{RQ2.} Which part of the sheltering response changes across repeated warnings?

\item \textbf{RQ3.} How are subjective responses related to sheltering behavior across repeated warnings?

\item \textbf{RQ4.} Do these changes differ among the three warning modalities?
\end{itemize}

This work makes three contributions.
First, we show that behavioral and subjective responses to repeated warnings can change in different directions and at different times.
Second, we provide a behavioral decomposition of sheltering that separates activity before the final approach, the onset of that approach, and its execution.
Third, we show that non-sheltering responses often involve active movement rather than no response, highlighting the value of examining behavior beyond whether participants ultimately reach shelter.

\section{Related Work}

\subsection{Repeated Alerts, False Alarms, and Habituation}

Alerting systems are designed for repeated use, and syntheses of emergency warning practice identify responses to repeated messages as an important open question \citep{national2018emergency,sorensen2000hazard}.
HCI has investigated a related problem at the interface level: well-designed security warnings can affect user behavior \citep{egelman2008you}, yet users habituate to repeated presentations, while changes in appearance or placement can restore attention \citep{anderson2015polymorphic,vance2017we,petelka2019put}.
For natural hazard warnings, this concern is commonly framed as the \emph{cry-wolf effect} \citep{breznitz2013cry,Dow01011998,simmons2009false}, although evidence for a uniform decline in responsiveness is mixed \citep{ripberger2015false,trainor2015tornadoes,leclerc2015cry}.
A warning not followed by the announced hazard need not be interpreted simply as an error.
It may instead be experienced as a close call that reinforces threat credibility \citep{barnes2007false}.
Habituation research likewise emphasizes that adaptation is response-specific rather than global: different responses to the same repeated stimulus can change at different rates, and habituation in one response system can coexist with sensitization in another \citep{rankin2009habituation,thompson2009habituation,peeke2012habituation}.
Runs of warnings without the announced hazard may also shape expectations about what comes next.
The law of small numbers describes a tendency to expect short sequences to resemble the process that generates them, which can increase the subjective likelihood of an event after a run in which it has not occurred \citep{tversky1971belief}.
We therefore treat perceived likelihood, intention, trust, and risk perception as related but distinct responses that may change independently across repeated warnings.

\subsection{Warning Response as a Process}

Disaster research describes warning response as a process in which recipients interpret a message, seek confirmation, and decide what to do before taking protective action, often described as \emph{milling} \citep{drabek1999understanding,mileti1990communication,wood2018milling}.
Models of protective action and evacuation likewise emphasize the interaction among perceived risk, uncertainty, available information, and the choice to act \citep{lindell2012protective,lovreglio2016evacuation,kinateder2015risk}.
Evacuation and fire-safety research formalizes this temporal process by distinguishing \emph{pre-movement} time, covering recognition, interpretation, and preparation before movement toward safety, from \emph{movement} time, covering the physical trip to safety \citep{kuligowski2013predicting,purser2001quantification}.
This distinction matters because a shorter total response can reflect earlier action onset, faster execution, or both.
HCI research on risk communication adds that people form risk judgments by integrating digital, social, and contextual information \citep{bica2019communicating,pine2021making,soden2022insights,gui2017managing,jit2024writing,jit2026context,sarma2025more}, so activity before protective action, and trials without shelter entry, should not be reduced to delay or non-response.
However, this prior work describes the phases of a single response, leaving open which phase changes when the same warning is repeated.
We therefore study these phases separately across repeated warnings, including behavior on trials without shelter entry.

\subsection{VR for Natural Hazard Communication and Repeated Practice}

VR provides a controlled way to reproduce hazardous situations that would be difficult or unsafe to study directly.
Immersive environments have been used to communicate flood and storm risk \citep{sermet2018flood,oyshi2022floodvis,irby2009improving,simpson2022immersive}, study fire and wildfire evacuation \citep{kinateder2014virtual,molan2022can}, simulate tornado experiences \citep{mitsuhara2020comparative}, and examine later preparedness \citep{mol2022after}.
Reviews of VR evacuation research similarly emphasize the value of immersive environments for repeatable and interactive hazard scenarios \citep{feng2018immersive,gagliardi2023characterization}.
Behavior can be studied in VR because people tend to act as they would in the corresponding real situation when a first-person environment responds plausibly to their own actions \citep{slater2009place}.
For example, participants who experienced a virtual flood in the first person subsequently invested more in protective measures \citep{mol2022after}.
Methodological work nonetheless cautions against treating subjective presence alone as evidence of behavioral validity \citep{schwind2019using}. Repeated exposure in VR is also repeated practice.
Navigation through the same environment can build spatial knowledge and improve movement performance \citep{shi2021spatial}, while immersive repetition is used to train procedural skills \citep{chen2025bridging,jongbloed2024immersive}.
In addition, repeated first-person exposure to a feared situation reduces fear, which is the basis of VR exposure therapy \citep{powers2008virtual}.
Because adaptation and practice can develop simultaneously, we interpret within-session behavioral change as potentially reflecting both warning exposure and task practice.

\subsection{Warning Modality in Immersive Environments}

Immersive systems can deliver warnings through visual, auditory, and haptic channels.
Additional modalities can increase salience or provide redundant information \citep{martin2022multimodality,wu2020exploring}, but additional cues do not necessarily improve response.
Visual information can dominate auditory information in multimodal settings \citep{spence2012colavita}, and sensory augmentation in immersive safety applications does not uniformly improve behavioral realism \citep{shaw2019heat}.
Haptic feedback offers a channel that does not require visual attention and has been explored for enriching VR experiences and communicating environmental information \citep{israr2014feel,preechayasomboon2021haplets,gibbs2022comparison,katsiokalis2023gonature}, but whether haptics improve protective behavior when actionable instructions are already available remains unclear.
In addition, when a warning must be repeated, its presentation is one of the few properties a designer can change, and a presentation under which responses decline more slowly would be preferable.
However, prior multimodal warning research has mostly examined a single exposure, so we ask whether change across repeated warnings differs among three implemented warning modalities.

\section{Method}

We conducted an IRB-approved within-participants VR tornado-warning experiment \citep{xu2024shelter} in which each participant experienced 66 warning trials across three warning-modality blocks.
We used VR because our questions require a hazard that follows some warnings and is experienced by the participant, with the same series of warnings and outcomes for every participant: a tornado that damages a house cannot be presented in a physical laboratory, and field and survey studies cannot control what each person experiences.
In addition, VR records movement continuously.

\subsection{VR System}

\begin{figure*}[t]
    \centering
    \includegraphics[width=\textwidth]{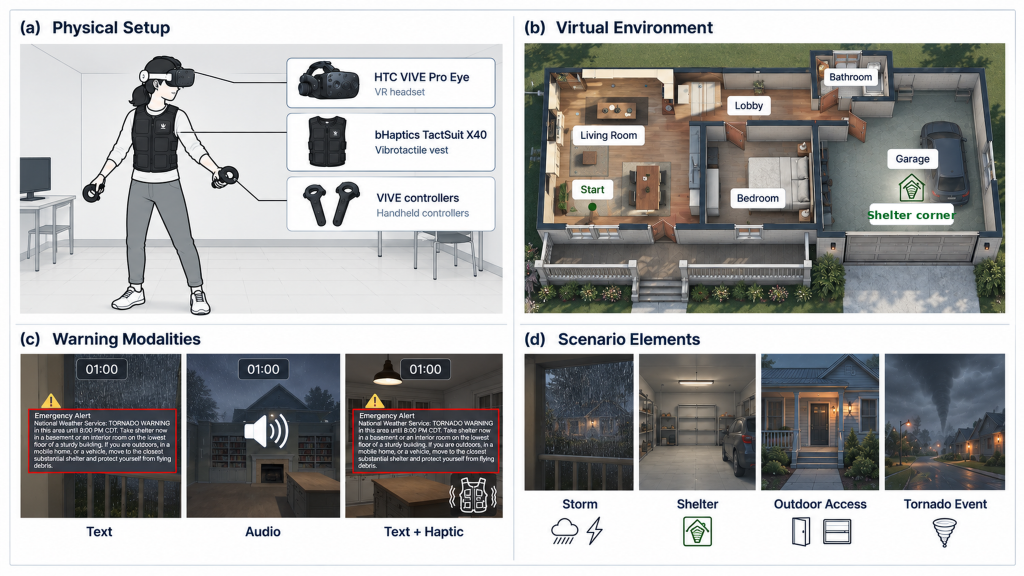}
    \caption{
    Overview of the experimental setup and VR environment.
    (a) Physical VR setup.
    (b) Top-down view of the virtual house and designated shelter area.
    (c) The three warning modalities used in the study.
    (d) Representative scenario elements.
    }
    \Description{
    Four sub-figures showing the VR study setup and environment.
    Sub-figure (a) shows a participant wearing a headset and haptic vest and holding two controllers.
    Sub-figure (b) shows a top-down floor plan of the virtual house, with the start location and shelter corner marked.
    Sub-figure (c) shows examples of the text, audio, and text-plus-haptic warning conditions.
    Sub-figure (d) shows views of the storm, shelter, outdoor access, and tornado.
    }
    \label{fig:experimental_overview}
\end{figure*}

\subsubsection{Apparatus}

The VR environment was developed in Unity3D (version 2019.4.30f1) \citep{unity} and presented using an HTC VIVE Pro Eye head-mounted display (HMD) \citep{HTC}.
Participants also wore a bHaptics TactSuit X40 vest with 40 vibrotactile actuators \citep{X40}.
The application ran on a desktop computer equipped with an NVIDIA GeForce RTX 4090 GPU, an Intel Core i9-11900K CPU, and 64~GB of RAM. Participants navigated using arm-swing locomotion: swinging the handheld controllers moved the viewpoint forward at a speed proportional to swing frequency.
We chose arm swinging because the virtual house and yard were larger than the tracked area, which excluded real walking, and because it keeps movement continuous and dependent on physical effort \citep{boletsis2017new}, whereas teleportation would have removed the travel on which our timing measures depend.
However, arm swinging is not natural walking and improves with practice, which we examine in Section~\ref{sec:practice}.
Headset position and orientation were recorded at 90~Hz throughout each trial.

\subsubsection{Virtual Environment}

The virtual environment represented a suburban neighborhood on a stormy night, with continuous rain and randomized lightning and thunder.
These storm cues were present on every trial and therefore did not indicate whether a tornado would follow.
Each trial began in the living room of a single-story house containing a lobby, bedroom, bathroom, and garage, as illustrated in Figure~\ref{fig:experimental_overview}b. A corner of the garage was designated as the shelter area, and two ``severe weather shelter area'' signs marked the garage's interior door, which was reached from the living room through a hallway. Participants could move freely throughout the house and outdoors via the front door or garage.
On tornado trials, participants outside the shelter saw the tornado damage the house, while participants inside the designated shelter area heard the tornado but did not see the damage.
The tornado arrived late in the countdown.
No score, penalty, or reward was given, and a trial without a tornado ended when the countdown expired.

\subsubsection{Warning Modalities}
Each block used one of three implemented warning modalities: text, audio, or text with haptic feedback, illustrated in Figure~\ref{fig:experimental_overview}c.
A 60-second countdown timer remained visible throughout every trial.
Table~\ref{tab:warning_modalities} summarizes the warning content, timing, additional cues, and tornado schedule.
The text condition was modeled on the Wireless Emergency Alerts that U.S.~residents receive on their phones, and the audio condition on a broadcast warning followed by a siren.
The third condition added vest vibration to the text warning rather than presenting it alone, because vibration cannot convey what the hazard is or what to do.
The vest vibrated at warning onset and then in synchrony with rain and thunder.
The haptic feedback was included in the VR system to make the virtual storm more immersive, which is why it was delivered through a vest and continued with the storm.
Hence, this condition tests whether added tactile feedback changes the response to a text warning, not the effect of a haptic warning, and it does not represent the brief vibration of a phone or watch.
The modalities were therefore not a pure sensory-channel manipulation: the text was hidden for 10~s so that it did not block the view, the audio condition did not provide persistent visual instructions, and the text\,+\, haptic condition added vibration to the text presentation.
We interpret modality comparisons as comparisons among these implemented warning presentations rather than as isolated effects of sensory modality.

\subsection{Study Design}
The within-participants design included three warning modality blocks.
We counterbalanced their order using all six possible sequences, with four participants assigned to each sequence.
Each block contained 22 60-second warning trials, three followed by a tornado and 19 not followed by one.
Tornado trials, as illustrated in Table~\ref{tab:warning_modalities}, were fixed across participants and were not disclosed, yielding nine tornado trials and 57 non-tornado warning trials per participant.
Each block contained one tornado in each of three windows (trials 6--8, 14--15, and 21--22), and each tornado was preceded by at least five warnings without one.
The positions of the first two tornadoes differed between modalities so that participants could not predict the tornado trials of a later block from those of an earlier block.
Therefore, modality is confounded with the tornado schedule, which counterbalancing block order does not remove, and warning history within a block is tied to trial position.

\begin{table*}[t]
\caption{The three implemented warning modalities.
The protective-action message was held constant, but persistence, additional cues, and the tornado schedule differed.}
\label{tab:warning_modalities}
\small
\begin{tabular}{p{0.09\textwidth}p{0.26\textwidth}p{0.21\textwidth}p{0.17\textwidth}p{0.09\textwidth}}
\toprule
\textbf{Modality} & \textbf{Participant-facing warning} & \textbf{Timing within the 60-s trial} & \textbf{Additional cue} & \textbf{Tornado \mbox{trials}} \\
\midrule
Text & Head-locked message modeled after a U.S.\ Wireless Emergency Alert, instructing participants to take shelter immediately. & Text shown 0--20~s, hidden 20--30~s, shown 30--60~s. & None. & 7, 15, 21 \\
\midrule
Audio & The same protective-action message played through the headset without visible text. & Spoken warning with alert tone for about 20~s, then a continuous NOAA-style siren for the rest of the trial. & Continuous siren after the spoken message. & 8, 15, 21 \\
\midrule
Text\,+\,haptic & The same text presentation as the text modality. & Text timing identical to the text modality. & Vest vibration at warning onset, then pulses synchronized with rain and thunder. & 6, 14, 21 \\
\bottomrule
\end{tabular}
\end{table*}

\subsection{Participants and Procedure}

\begin{figure*}[t]
    \centering
    \includegraphics[width=0.75\textwidth]{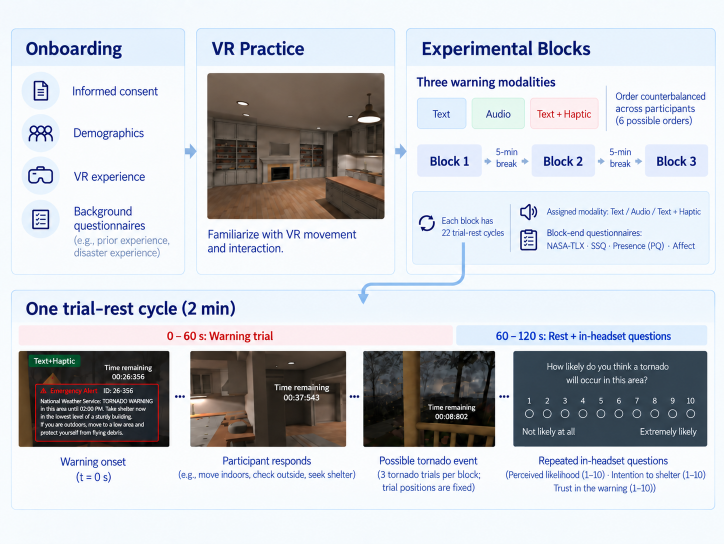}
    \caption{Overview of the experimental procedure.
    Participants completed onboarding and VR practice before three counterbalanced warning-modality blocks.
    The lower sub-figure illustrates the structure of a single warning--rest cycle.}
    \Description{Flow diagram of the experimental procedure.
    The upper sequence shows onboarding, VR practice, and three warning-modality blocks presented in counterbalanced order.
    Each block contains repeated warning--rest cycles.
    The lower sequence shows one cycle progressing from warning onset through the participant's response and a possible tornado event, followed by in-headset ratings during the rest period.
    }
    \label{fig:experiment_procedure}
\end{figure*}

We recruited 27 participants (21 men and 6 women) from a university and compensated them \$45 for an approximately three-hour session.
Three participants (1 man and 2 women) discontinued because of VR sickness, leaving a final sample of \(N=24\) (20 men and 4 women).
Participants ranged in age from 18 to 44 years (\(M=29.5\), \(SD=4.7\)).
A background questionnaire collected demographic information and prior hazard, gaming, and VR experience. After informed consent and the background questionnaire, participants were instructed to wear the headset and haptic vest. VR practice was criterion-based rather than time-fixed. Participants practiced locomotion and interaction in the virtual environment.
Formal trials began once participants reported that they were comfortable using the VR system.
Participants were told that each 60-second trial would include a tornado warning and that a tornado might or might not occur, and were instructed to act as they would at home.
The warning message itself instructed them to take shelter (Table~\ref{tab:warning_modalities}).
All participants knew the location of the shelter before the first warning.
They were not guided to it: they found it on their own while exploring the virtual environment during practice.
On the first warning of the session, 13 of the 23 participants with a position log entered the shelter, and eight of them went there without first going outdoors or into another room.
By the fifth warning, 20 of the 24 participants had entered it at least once.
Each 60-second warning trial was followed by a 60-second rest period during which participants remained in the headset and answered three questions.
After each block, participants removed the headset, completed the block-end questionnaires, and took a five-minute break.

\subsection{Measures}

\subsubsection{Behavioral Measures}

We resampled headset position data recorded at 90~Hz to 10~Hz for behavioral analysis.
We defined five horizontal-plane regions, which are the shelter, the living room, the route to the shelter, the outdoor area, and other indoor space.
The route included the hallway and the turn into the garage, and all other space outside the shelter counted as off-route for the onset definition below.

Shelter entry was measured in two ways.
During the session, the experimenter noted the time of first shelter entry and the cumulative time in shelter for each trial, in whole seconds from the on-screen countdown.
However, the application logged head position but not entries into the shelter area, and the extent of that area within the garage was not retained in the exported data.
Because the analysis of movement requires shelter entry to be located within each trajectory, we derived it from the position logs, using the footprint of the garage as the shelter region: a $7.0\times4.5$~m rectangle bounded toward the hallway by the threshold of the signed interior door, as shown in Figure~\ref{fig:traces}.
The two sources agreed on shelter entry on 89.4\% of trials (Cohen's $\kappa=.76$), with similar agreement in every block (88.6--90.0\%) and modality (89.3--89.5\%), and the entry times recorded by both correlated at $r=.87$ (median absolute difference 1.1~s).
Disagreements mostly concerned brief entries late in the trial.
Agreement was lower for every smaller region that we examined, including each half or quarter of the garage (at most 88.6\%).

For each trajectory, we calculated three primary measures: \textit{shelter entry}, \textit{time to entry}, and \textit{time in shelter}.
Shelter entry indicated whether the participant entered the shelter region during the 60-second trial.
Time to entry was measured from warning onset to the participant's first shelter entry.
Time in shelter was the total time spent inside the shelter region during the trial, including repeated entries, and was zero for trials without shelter entry.
Because participants could leave the shelter again, we also recorded whether they were inside it at the end of the position record.

For trials with shelter entry, we separated response timing into final-approach onset and execution time.
\textit{Final-approach onset} was defined as the end of the last period of at least one second spent off the route before shelter entry.
The one-second threshold was used to exclude brief boundary crossings rather than to represent a theoretically meaningful duration.
We treat final-approach onset as a behavioral marker of when participants began their final movement toward shelter, not as a direct measure of when they cognitively decided to shelter.
\textit{Execution time} was the interval from final-approach onset to shelter entry, and \textit{approach speed} was the final-approach path length divided by its duration.
Before onset, we also measured distance moved, the time spent moving and near-stationary (above and below 0.2~m/s), and whether the participant went outdoors.
Speed while moving was the mean speed above 0.2~m/s.
As a robustness check, we repeated the phase analysis using an alternative onset defined as the last departure from the living room before shelter entry.

We classified every trial without shelter entry as remaining in place (less than 5~m of total movement), going outdoors (at least one second outdoors), or moving indoors (otherwise).

\subsubsection{Subjective Measures}
\label{sec:subjective}

During the 60-second rest after each trial, participants answered three questions on 1--10 scales, reproduced verbatim here.
\textit{Perceived likelihood} asked, ``How likely do you think a tornado will occur in this area?''
\textit{Intention} asked, ``How likely are you to seek shelter in the subsequent trial?''
\textit{Trust} asked, ``How much do you trust the risk communication you received in this trial?''
The likelihood item referred to the local natural hazard rather than to a specific future trial, so we interpret it as perceived hazard likelihood at that point in the session rather than as a prediction for the next warning.

After each block, participants completed the NASA Task Load Index (NASA-TLX) \citep{hart2006nasa}, the Simulator Sickness Questionnaire (SSQ) \citep{kennedy1993simulator}, and the Presence Questionnaire (PQ), for which we report the 19-item total score \citep{witmer1998measuring,witmer2005factor,schwind2019using}. Participants also rated fear, anxiety, information overload, distraction, immersion, and perceived risk on 1--7 scales.
Fear and anxiety came from two separately administered adjective checklists assembled for this study, so we treat them as related indices of negative affect rather than distinct validated constructs.
The fear index comprised three adjectives (within-block \(\alpha=.87\)--.90~\citep{cronbach1951coefficient}) and the anxiety index ten (\(\alpha=.96\)--.97).

\subsection{Analysis}
\label{sec:analysis}

\subsubsection{Analyzed Trials}
The 24 participants completed 1,584 trials (\(24\times3\times22\)).
We excluded 216 tornado trials because behavior after tornado appearance no longer reflected response to the warning alone and their position logs were not saved, as well as one trial with a missing experimenter record, six with inconsistent records, and 24 without saved position logs.
The 31 excluded non-tornado trials comprised 10 text, 5 audio, and 16 text\,+\,haptic trials, and 15, 10, and 6 trials in Blocks~1--3.
The final analysis set contained 1,337 non-tornado warning trials, with 51--57 trials per participant.
Seventy-seven of the analyzed position logs ended before 55~s (27, 20, and 30 by modality and 26, 30, and 21 by block).
Since early termination could disproportionately affect late shelter entries and observed time in shelter, we repeated the main analyses without these trials, and the substantive conclusions were unchanged.

\subsubsection{Models}
\label{sec:models}
We analyzed every trial-level outcome with the same kind of model: population-averaged regression using generalized estimating equations (GEE)~\citep{liang1986longitudinal} with participant as the clustering unit, an exchangeable working correlation, and bias-reduced robust standard errors suited to a small number of clusters~\citep{mancl2001covariance}, with $t$ and $F$ reference distributions based on the 24 participants.
We chose cluster-robust inference at the participant level because it remains valid when modality and block position vary between blocks within a participant and when participants differ in how they change across warnings.
Time in shelter, time to entry, final-approach onset, execution time, and the three ratings, which we modeled as interval-scaled outcomes, used an identity link, and shelter entry and outdoor movement used a logit link, for which odds ratios (ORs) above 1 indicate higher odds of the outcome.
Time to entry was restricted to the 60-second trial, with trials without shelter entry contributing 60~s~\citep{royston2013restricted}. Unlike a proportional-hazards model, this analysis expresses differences in seconds and does not assume proportional hazards, which did not hold for block position.

All trial-level models included warning modality, block position, run length, and the number of tornadoes already experienced within the current block.
Run length was defined as the number of consecutive preceding warnings without a tornado and reset at the start of each block and immediately after a tornado.
Because tornado positions were fixed within each warning modality, run length and the number of prior tornadoes were closely related to the trial progress within each block.
Their coefficients therefore cannot separate warning-history effects from task practice, fatigue, or other time-on-task changes that accumulated within a block.
We interpret these terms descriptively as change over the fixed warning schedule rather than as causal effects of false-alarm history or tornado exposure. To examine whether trial-level ratings were related to subsequent behavior, we related each trial's behavioral outcomes and final-approach onset to ratings reported after the preceding trial, centered within participant and block.
As a check that does not depend on a regression model, we repeated each block and modality comparison on participant means and each run-length effect on slopes estimated separately for each participant~\citep{matthews1990analysis}.
We analyzed block-level outcomes using Friedman tests.
Analyses were conducted in Python using statsmodels \citep{seabold2010statsmodels} and lifelines \citep{davidson2019lifelines}.

\subsubsection{Research Questions and Analyses}
Table~\ref{tab:rqmap} links each research question to its outcomes, to the change that habituation would predict for them, and to its analyses.
Because activity before the final approach is not itself the protective response, we counted two changes in it as evidence of habituation: a later onset of the final approach, and more warnings on which participants remained in place.
The \emph{primary} analyses are the effects of block position and run length on the three sheltering outcomes (RQ1) and on the three ratings, together with the change in fear and anxiety across blocks (RQ3).
The decomposition of the sheltering response (RQ2) and the relationship between ratings and behavior on the following warning (RQ3) are \emph{secondary}, and all comparisons involving modality (RQ4) and the analyses in Section~\ref{sec:practice} are \emph{exploratory}.
We report unadjusted $p$-values and note which primary results survive a Holm correction~\citep{holm1979simple}.
For modality, we addressed the confound with the tornado schedule by restricting the comparison to trial positions at which the hazard history was identical, by adding a fixed effect for trial position, and by comparing the first block between participants.

\begin{table*}[t]
\caption{Research questions, outcomes, the change that habituation would predict, and analyses.
Trial-level analyses use the GEE models described in Section~\ref{sec:models}.}
\label{tab:rqmap}
\small
\begin{tabular}{p{0.16\textwidth}p{0.215\textwidth}p{0.18\textwidth}p{0.235\textwidth}p{0.085\textwidth}}
\toprule
\textbf{Question} & \textbf{Outcomes} & \textbf{Habituation predicts} & \textbf{Analysis} & \textbf{Status} \\
\midrule
\raggedright RQ1. Does sheltering decline? & \raggedright Shelter entry, time to entry, time in shelter. Inside the shelter at the end (secondary). & \raggedright Fewer entries, later entry, less time in shelter. & \raggedright Block position, run length, prior tornadoes (Section~\ref{sec:rq1}). & Primary \\
\midrule
\raggedright RQ2. Which part of the response changes? & \raggedright Final-approach onset, execution time. Activity before onset and without entry. & \raggedright Later onset, longer execution, more warnings without activity. & \raggedright Trials with shelter entry. Alternative onset definition (Sections~\ref{sec:overview},~\ref{sec:rq2}). & Secondary \\
\midrule
\raggedright RQ3. How are subjective responses related to behavior? & \raggedright Trust, perceived likelihood, intention (each trial). Fear, anxiety (each block). & \raggedright Lower ratings. & \raggedright Block position, run length, and their interaction (secondary). Friedman tests (Section~\ref{sec:rq3}). & Primary \\
 & \raggedright Rating after one warning and sheltering on the next. & \raggedright None. Tests the assumed link. & \raggedright Ratings centered within participant and block. & Secondary \\
\midrule
\raggedright RQ4. Do changes differ among modalities? & \raggedright All of the above. & \raggedright A slower decline under one modality. & \raggedright Modality terms and interactions. Schedule-controlled comparisons (Section~\ref{sec:rq4}). & Exploratory \\
\bottomrule
\end{tabular}
\end{table*}

\section{Results}

\subsection{Movement Patterns in Sheltering and Non-Sheltering Responses}
\label{sec:overview}

\begin{figure*}[t]
  \centering
  \includegraphics[width=0.85\textwidth]{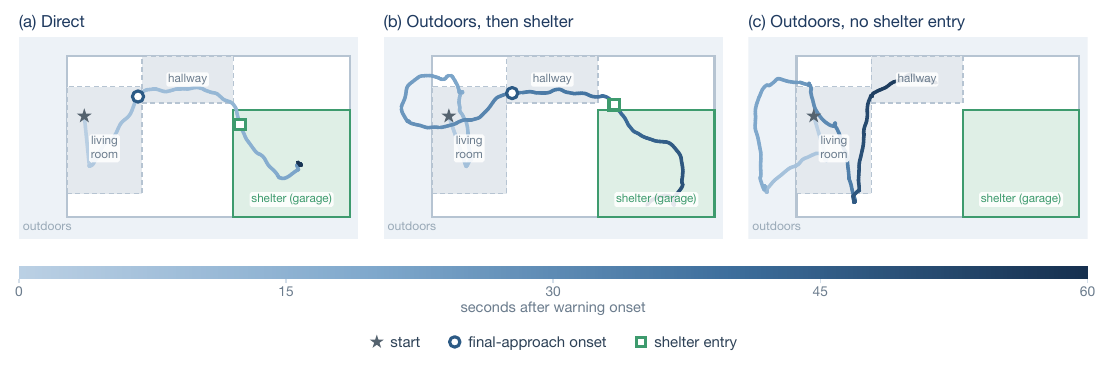}
  \caption{Representative head-position trajectories for three warning responses, colored by time since warning onset.
  (a) Direct sheltering, with final-approach onset at 9 s and shelter entry at 14 s.
  (b) Outdoor movement before sheltering, with onset at 34 s and entry at 40 s.
  (c) Outdoor movement without shelter entry, including 18 s spent outdoors.
  The star, circle, and square mark trial start, final-approach onset, and shelter entry, respectively.
  The green rectangle is the shelter region, the footprint of the garage.
  }
  \Description{Three floor-plan trajectories illustrate different warning responses.
  The first moves nearly directly from the living room through the hallway to the garage shelter.
  The second loops outdoors before returning indoors and entering the shelter.
  The third moves indoors and outdoors but never reaches the shelter.
  Trajectory color progresses from light to dark with elapsed time, and symbols mark the start, final-approach onset, and shelter entry where applicable.}
  \label{fig:traces}
\end{figure*}

\begin{figure*}[t]
  \centering
  \includegraphics[width=0.85\textwidth]{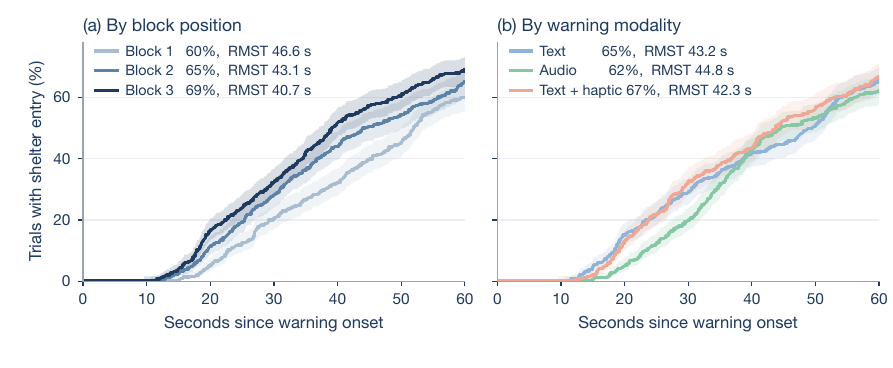}
  \caption{Cumulative shelter entry within the 60-second warning trial, estimated with Kaplan–Meier curves and 95\% confidence bands, by (a) block position and (b) warning modality.
  Percentages indicate the share of trials with shelter entry.
  RMST denotes restricted mean time to entry within the 60-second trial.
  }
  \Description{Two plots show cumulative shelter entry over the 60-second warning period.
  In (a), the curves for Blocks 1, 2, and 3 increasingly separate over time, with later blocks showing earlier shelter entry.
  In (b), the curves for text, audio, and text plus haptic warnings are close and their confidence bands overlap.
  Shaded bands indicate 95\% confidence intervals.}
  \label{fig:km}
\end{figure*}

Participants entered the shelter on 866 of the 1,337 analyzed warning trials (64.8\%).
Among these trials, the median time to entry was 33~s after warning onset (interquartile range (IQR) = 23--44~s).
Only one shelter entry (0.1\%) occurred within the first 10~s, whereas 17\% occurred during the final 10~s.
Participants spent much of the time before shelter entry in the period before the final approach began: median final-approach onset was 22~s after warning onset (IQR = 14--35~s), while the final approach itself took a median of 7.6~s (IQR = 5--12~s).
Final-approach onset was strongly related to entry time ($r = .87$), whereas execution time showed a weaker relationship ($r = .21$).
Figure~\ref{fig:traces} illustrates representative response trajectories, and Figure~\ref{fig:km} shows cumulative shelter entry over the 60-second trial. Participants often moved around before entering the shelter.
Before final-approach onset, participants moved a median of 11.9~m and were near-stationary for 45\% of the time, and 228 of the 866 shelter-entry trials (26\%) included outdoor movement.
For the 22 participants who contributed both types of shelter-entry trials, final-approach onset was 11.2~s later when participants went outdoors than when they did not (34.6 vs.\ 23.4~s, $t(21)=6.6$, $p<.001$).
Non-sheltering responses were rarely inactive: among the 471 trials without shelter entry, participants remained in place on only 10 trials (2\%), moved indoors on 219 (46\%), and went outdoors on 242 (51\%).
Across all analyzed trials, 39\% included at least one second outdoors.

\subsection{Protective Behavior Across Repeated Warnings (RQ1)}
\label{sec:rq1}

\begin{figure*}[t]
\centering
\includegraphics[width=0.8\textwidth]{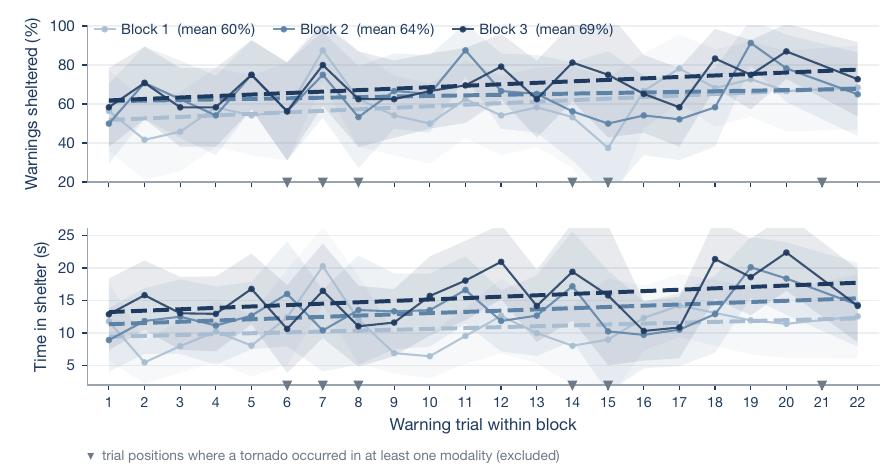}
\caption{Sheltering across the 22 warning positions within each block, by block position: percentage of warnings with shelter entry (upper) and mean time in shelter (lower).
Points show participant means with 95\% CIs, and dashed lines are least-squares fits. Legend percentages are averages over warning positions.
}
\Description{Two vertically stacked line plots show responses across warning positions 1–22 for Blocks 1, 2, and 3.
The upper sub-figure plots the percentage of warnings with shelter entry and the lower sub-figure plots time spent in shelter.
Observed values fluctuate across individual warning positions, while dashed fitted lines summarize the overall within-block trends.
Later blocks generally appear higher than earlier blocks.
Triangles along the horizontal axis indicate positions where tornado trials were excluded.}
\label{fig:sheltering}
\end{figure*}

We examined changes in protective behavior at three levels: across blocks, within runs of warnings without a tornado, and after participants had experienced tornadoes.
Table~\ref{tab:sheltering} presents the detailed quantitative results, and Figures~\ref{fig:km}a and~\ref{fig:sheltering} show the corresponding patterns.

\subsubsection{Across Blocks}

Compared with Block~1, participants spent 4.77~s more time in shelter in Block~3 (95\% CI $[2.20,7.35]$, $p<.001$) and entered 5.87~s earlier (95\% CI $[-9.41,-2.33]$, $p=.002$).
Restricted mean time to entry decreased from 46.6~s in Block~1 to 43.1~s in Block~2 and 40.7~s in Block~3.
Comparisons of participant means gave the same result (4.81~s, $t(23)=3.60$, $p=.002$, and $-5.90$~s, $t(23)=-3.41$, $p=.002$).
The proportion of trials with shelter entry was 60\%, 65\%, and 69\% in Blocks~1--3, but the Block~3 versus Block~1 contrast was not statistically reliable (OR = 1.50, 95\% CI $[0.84,2.68]$, $p=.16$).
Participants were also no more likely to be inside the shelter at the end of the trial: they were inside when the position record ended on 44\% of trials (45\%, 40\%, and 47\% in Blocks~1--3, OR = 1.07, 95\% CI $[0.58,1.99]$, $p=.81$).
Therefore, the results support earlier shelter entry and more time in shelter in later blocks, but not a higher probability of entering the shelter or of being inside it when the countdown ended.

\subsubsection{Within Runs of Warnings Without a Tornado}

Before participants had experienced any tornado, shelter-entry rates across the first five warnings of Block~1 were 57\%, 42\%, 46\%, 58\%, and 54\%.
We did not observe a decline in time in shelter ($b=-0.26$~s per warning, 95\% CI $[-2.42,1.90]$, $p=.81$) or shelter-entry odds (OR = 1.05, 95\% CI $[0.79,1.38]$, $p=.74$).
However, with 24 participants contributing five trials each, these confidence intervals remain compatible with both a decline and no change. Across all blocks, each additional warning in a run was related to 0.85~s more time in shelter (95\% CI $[0.22,1.47]$, $p=.010$), 11\% higher odds of shelter entry (OR = 1.11, 95\% CI $[1.02,1.21]$, $p=.016$), and entry 0.85~s earlier (95\% CI $[-1.48,-0.22]$, $p=.011$).
Within Block~1 alone, in which trust declined (Section~\ref{sec:rq3}), the run-length slopes showed no reliable decline in time in shelter ($b=0.36$~s per warning, 95\% CI $[-0.47,1.20]$) or shelter entry (OR = 1.07, 95\% CI $[0.96,1.19]$).

\begin{table*}[t]
  \centering
  \caption{Sheltering outcomes (1{,}337 trials).
  Models are population-averaged regressions (GEE) with participant as the cluster. Text and Block~1 are the reference levels, and run length is the number of consecutive preceding warnings without a tornado.
  Negative coefficients for time to entry indicate earlier entry.
  Boldface marks estimates with $p<.05$. }
  \label{tab:sheltering}
  \footnotesize
  \setlength{\tabcolsep}{4.5pt}
  \renewcommand{\arraystretch}{1.08}

  \begin{tabular}{@{}l rr rr rr@{}}
    \toprule
    & \multicolumn{2}{c}{Time in shelter (s)}
    & \multicolumn{2}{c}{Shelter entry}
    & \multicolumn{2}{c}{Time to entry (s)} \\
    \cmidrule(lr){2-3}\cmidrule(lr){4-5}\cmidrule(lr){6-7}
    Predictor
    & {$b$ [95\% CI]} & {$p$}
    & {OR [95\% CI]} & {$p$}
    & {$b$ [95\% CI]} & {$p$} \\
    \midrule

    Audio vs.\ text
    & $-$1.36 [$-$4.64, 1.92] & \phantom{<}.399
    & 0.87 [0.48, 1.58] & \phantom{<}.629
    & 1.39 [$-$2.37, 5.14] & \phantom{<}.453 \\

    Text\,+\,haptic vs.\ text
    & 0.98 [$-$2.12, 4.07] & \phantom{<}.520
    & 1.03 [0.56, 1.89] & \phantom{<}.915
    & $-$0.70 [$-$4.23, 2.82] & \phantom{<}.684 \\

    Block 2 vs.\ Block 1
    & 2.64 [$-$0.94, 6.22] & \phantom{<}.141
    & 1.28 [0.73, 2.26] & \phantom{<}.377
    & $-$3.43 [$-$7.44, 0.58] & \phantom{<}.090 \\

    Block 3 vs.\ Block 1
    & \textbf{4.77 [2.20, 7.35]} & <.001
    & 1.50 [0.84, 2.68] & \phantom{<}.157
    & \textbf{$-$5.87 [$-$9.41, $-$2.33]} & \phantom{<}.002 \\

    Run length (+1 warning)
    & \textbf{0.85 [0.22, 1.47]} & \phantom{<}.010
    & \textbf{1.11 [1.02, 1.21]} & \phantom{<}.016
    & \textbf{$-$0.85 [$-$1.48, $-$0.22]} & \phantom{<}.011 \\

    Prior tornadoes in block (+1)
    & \textbf{1.38 [0.45, 2.32]} & \phantom{<}.005
    & \textbf{1.24 [1.06, 1.46]} & \phantom{<}.011
    & \textbf{$-$2.18 [$-$3.24, $-$1.13]} & <.001 \\

    \addlinespace[2pt]
    \cmidrule(l{0pt}r{0pt}){1-7}
    \addlinespace[2pt]

    Joint test: modality
    & \multicolumn{2}{c}{$F(2,22)=1.60$, $p=.225$}
    & \multicolumn{2}{c}{$F(2,22)=0.33$, $p=.722$}
    & \multicolumn{2}{c}{$F(2,22)=0.90$, $p=.422$} \\

    Joint test: block position
    & \multicolumn{2}{c}{$F(2,22)=7.47$, $p=.003$}
    & \multicolumn{2}{c}{$F(2,22)=1.03$, $p=.375$}
    & \multicolumn{2}{c}{$F(2,22)=6.00$, $p=.008$} \\

    \bottomrule
  \end{tabular}
\end{table*}

\subsubsection{After Tornadoes}

Protective behavior also differed after participants had experienced tornadoes within a block.
Each prior tornado was related to 1.38~s more time in shelter (95\% CI $[0.45,2.32]$, $p=.005$), 24\% higher odds of shelter entry (OR = 1.24, 95\% CI $[1.06,1.46]$, $p=.011$), and entry 2.18~s earlier (95\% CI $[-3.24,-1.13]$, $p<.001$).

\subsection{Which Part of the Sheltering Response Changed (RQ2)}
\label{sec:rq2}

\subsubsection{Final-Approach Onset and Execution}

Among trials with shelter entry, time to entry was 4.63~s shorter in Block~3 than in Block~1 (95\% CI $[-7.78,-1.49]$, $p=.006$).
Under the primary phase definition (Table~\ref{tab:phases}), final-approach onset occurred 2.47~s earlier in Block~3 (95\% CI $[-5.04,0.09]$, $p=.058$), and execution time was 2.11~s shorter (95\% CI $[-4.08,-0.15]$, $p=.036$).
However, this division depended on how final-approach onset was defined: under the alternative onset definition, onset was 4.20~s earlier in Block~3 (95\% CI $[-6.28,-2.11]$, $p<.001$), whereas the execution-time difference was no longer reliable ($b=-0.49$~s, $p=.74$).
The more consistent finding is therefore an earlier onset of the final approach.

\begin{table*}[t]
  \centering
  \caption{Timing of the two phases of a sheltering response.
  Both outcomes are estimated on the 866 trials with shelter entry, with the model specification of Table~\ref{tab:sheltering}.
  Boldface marks estimates with $p<.05$. }
  \label{tab:phases}
  \footnotesize
  \setlength{\tabcolsep}{4.5pt}
  \renewcommand{\arraystretch}{1.08}

  \begin{tabular}{@{}l rr rr@{}}
    \toprule
    & \multicolumn{2}{c}{Final-approach onset (s)}
    & \multicolumn{2}{c}{Execution time (s)} \\
    \cmidrule(lr){2-3}\cmidrule(lr){4-5}
    Predictor
    & {$b$ [95\% CI]} & {$p$}
    & {$b$ [95\% CI]} & {$p$} \\
    \midrule

    Audio vs.\ text
    & 1.88 [$-$1.40, 5.15] & \phantom{<}.248
    & $-$0.56 [$-$2.37, 1.25] & \phantom{<}.530 \\

    Text\,+\,haptic vs.\ text
    & $-$0.23 [$-$2.85, 2.39] & \phantom{<}.860
    & $-$0.22 [$-$2.11, 1.67] & \phantom{<}.810 \\

    Block 2 vs.\ Block 1
    & $-$1.64 [$-$4.89, 1.62] & \phantom{<}.309
    & $-$0.30 [$-$2.06, 1.45] & \phantom{<}.724 \\

    Block 3 vs.\ Block 1
    & $-$2.47 [$-$5.04, 0.09] & \phantom{<}.058
    & \textbf{$-$2.11 [$-$4.08, $-$0.15]} & \phantom{<}.036 \\

    Run length (+1 warning)
    & $-$0.22 [$-$0.74, 0.31] & \phantom{<}.407
    & $-$0.19 [$-$0.46, 0.09] & \phantom{<}.180 \\

    Prior tornadoes in block (+1)
    & $-$1.03 [$-$2.08, 0.01] & \phantom{<}.052
    & $-$0.36 [$-$1.00, 0.28] & \phantom{<}.258 \\

    \addlinespace[2pt]
    \cmidrule(l{0pt}r{0pt}){1-5}
    \addlinespace[2pt]

    Joint test: modality
    & \multicolumn{2}{c}{$F(2,22)=1.48$, $p=.250$}
    & \multicolumn{2}{c}{$F(2,22)=0.21$, $p=.810$} \\

    Joint test: block position
    & \multicolumn{2}{c}{$F(2,22)=1.91$, $p=.172$}
    & \multicolumn{2}{c}{$F(2,22)=3.15$, $p=.063$} \\

    \bottomrule
  \end{tabular}
\end{table*}

\subsubsection{Behavior Before the Final Approach}

Behavior before the final approach changed little across repeated warnings.
The odds of going outdoors did not vary reliably with block position, run length, or prior tornadoes within the block (all $p\geq.16$).
Among trials with shelter entry, participants went outdoors before final-approach onset on 27\%, 28\%, and 24\% of trials in Blocks~1--3, respectively, and moved 15.1, 15.4, and 15.2~m before onset (participant means, $p=.80$).
Thus, participants reached shelter faster across blocks without a corresponding reduction in how much they moved beforehand.
Instead, the time participants spent near-stationary before onset decreased from 12.6~s in Block~1 to 10.7~s in Block~3 (participant means, $p=.029$, model $p=.10$), whereas the time they spent moving changed less (14.2 and 13.4~s, $p=.37$).
Inactivity did not increase either: participants remained in place on 1, 6, and 3 trials in Blocks~1--3.

\subsection{Subjective Responses Across Repeated Warnings (RQ3)}
\label{sec:rq3}

\subsubsection{Perceived Likelihood and Intention}

Perceived tornado likelihood ($M=6.3$) and intention to shelter ($M=7.1$) did not differ reliably between blocks (Table~\ref{tab:subjective}a).
The block~$\times$~run-length interaction was reliable for perceived likelihood ($F(2,22)=3.92$, $p=.035$) but not for intention ($F(2,22)=1.57$, $p=.23$).
Neither rating changed reliably with run length in Block~1, whereas both increased across longer runs in Blocks~2 and~3.
For perceived likelihood, the run-length slopes were $b=0.14$ and $b=0.16$ in Blocks~2 and~3, respectively ($p=.020$ and $p=.022$). For intention, they were $b=0.09$ and $b=0.14$ ($p=.021$ and $p=.009$).

\begin{figure*}[t]
  \centering
  \includegraphics[width=0.85\textwidth]{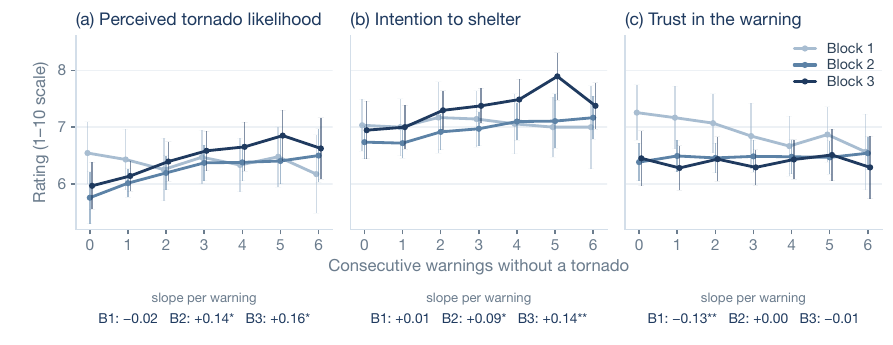}
  \caption{Trial-level ratings across runs of consecutive warnings without a tornado, shown separately by block position.
  Sub-figures show (a) perceived tornado likelihood, (b) intention to shelter, and (c) trust in the warning.
  Points are means with within-participant 95\% CIs (Cousineau–Morey), and the three panels share a vertical axis.
  The estimated change per additional warning in each block (B1--B3) is shown below each sub-figure (* \(p<.05\), ** \(p<.01\)).}
  \Description{Three line plots show ratings on a 1–10 scale as the number of consecutive warnings without a tornado increases, with separate lines for Blocks 1, 2, and 3.
  Perceived tornado likelihood and intention to shelter tend to increase across longer runs in the later blocks.
  Trust decreases most clearly across runs in Block 1 and changes little within runs in Blocks 2 and 3.
  Error bars show within-participant 95\% confidence intervals.}
  \label{fig:appraisals}
\end{figure*}

\subsubsection{Trust}

Trust in the warning averaged 6.6 on the 10-point scale ($SD=2.6$) and declined during the first block.
Across the first five warnings, before any tornado had occurred, mean trust fell from 7.9 to 6.6 ($b=-0.33$ per warning, 95\% CI $[-0.62,-0.05]$, $p=.024$).
The relationship between run length and trust changed across blocks ($F(2,22)=5.80$, $p=.009$, Figure~\ref{fig:appraisals}c).
Trust declined across longer runs only in Block~1 ($b=-0.13$ per warning, 95\% CI $[-0.21,-0.04]$, $p=.004$) and remained largely unchanged across runs in Blocks~2 and~3 ($b=0.00$ and $-0.01$, both $p>.8$).
Participant means decreased from 7.0 in Block~1 to 6.5 in Block~2 and 6.4 in Block~3, but the difference between Block~3 and Block~1 was not reliable ($b=-0.57$, 95\% CI $[-1.33,0.20]$, $p=.14$, Table~\ref{tab:subjective}a).

\subsubsection{Fear and Anxiety}

\begin{figure*}[t]
  \centering
  \includegraphics[width=0.7\textwidth]{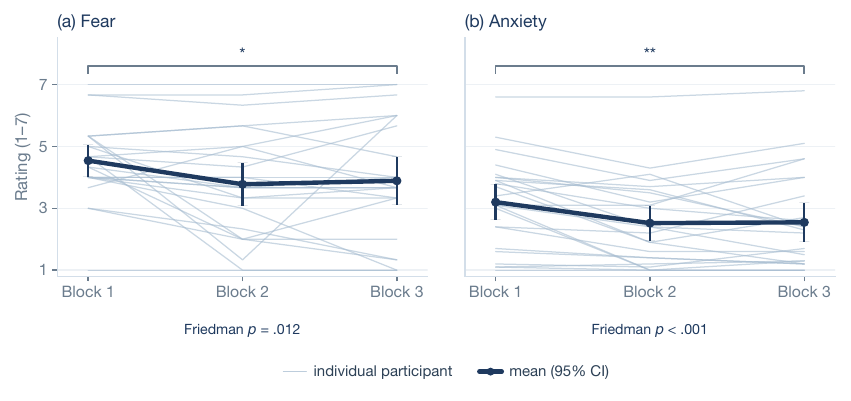}
  \caption{Fear and anxiety across the three blocks.
  Thin lines show individual participants, and the overlaid points and dark line show the group mean with 95\% CIs.
  Brackets indicate the Block 1 versus Block 3 comparison (*~$p<.05$, **~$p<.01$). Friedman-test \(p\)-values across all three blocks are shown below each sub-figure.
  }
  \Description{Two participant-level line plots show fear and anxiety ratings across Blocks 1, 2, and 3 on a 1–7 scale.
  Thin lines represent individual participants and show substantial variation.
  The overlaid group means decrease from Block 1 to Block 2 and remain at similar levels in Block 3 for both fear and anxiety.
  Brackets indicate the Block 1 versus Block 3 comparisons.}
  \label{fig:affect}
\end{figure*}

Figure~\ref{fig:affect} shows that fear and anxiety declined across blocks.
Mean fear decreased from 4.5 after Block~1 to 3.8 after Block~2 and 3.9 after Block~3 (Friedman $p=.012$).
Mean anxiety similarly decreased from 3.2 to 2.5 and 2.5 (Friedman $p<.001$).
Perceived risk to home, health, and finances, information overload, distraction, and immersion did not change reliably across blocks (all $p\geq.10$).

\subsubsection{Trial-Level Ratings and Subsequent Sheltering}

Trial-level ratings were related to sheltering behavior on the following warning (Table~\ref{tab:subjective}b).
Within participants and blocks, a one-point increase in intention to shelter was related to 1.50~s more time in shelter on the next warning (95\% CI $[0.76,2.24]$, $p<.001$) and 23\% higher odds of shelter entry (OR = 1.23, 95\% CI $[1.06,1.42]$, $p=.008$).
Higher perceived likelihood ($b=1.28$~s, OR = 1.18) and higher trust ($b=1.54$~s, OR = 1.20) showed the same pattern (all $p\leq.006$).
None of the three ratings was reliably related to final-approach onset on the following warning (all $p\geq.17$).
These relationships do not establish that the ratings caused subsequent sheltering behavior.

\begin{table*}[t]
  \centering
  \caption{Subjective responses across repeated exposure and their associations with behavior on the following warning.
  (a) reports trial-level rating models with the specification of Table~\ref{tab:sheltering}.
  (b) reports associations between each rating on the preceding trial, centered within participant and block, and behavior on the following warning.
  Boldface marks estimates with $p<.05$. }
  \label{tab:subjective}
  \footnotesize
  \setlength{\tabcolsep}{5pt}
  \renewcommand{\arraystretch}{1.08}

  \begin{tabular}{@{}l rr rr rr@{}}
    \toprule
    \phd{7}{(a)\quad Ratings across repeated exposure} \\
    \addlinespace[2pt]

    & \multicolumn{2}{c}{Perceived likelihood}
    & \multicolumn{2}{c}{Intention to shelter}
    & \multicolumn{2}{c}{Trust in the warning} \\
    \cmidrule(lr){2-3}\cmidrule(lr){4-5}\cmidrule(lr){6-7}

    Predictor
    & {$b$ [95\% CI]} & {$p$}
    & {$b$ [95\% CI]} & {$p$}
    & {$b$ [95\% CI]} & {$p$} \\
    \midrule

    Audio vs.\ text
    & $-$0.046 [$-$0.472, 0.381] & \phantom{<}.827
    & $-$0.018 [$-$0.699, 0.663] & \phantom{<}.957
    & 0.125 [$-$0.557, 0.807] & \phantom{<}.708 \\

    Text\,+\,haptic vs.\ text
    & 0.309 [$-$0.216, 0.834] & \phantom{<}.235
    & 0.080 [$-$0.495, 0.655] & \phantom{<}.777
    & 0.151 [$-$0.358, 0.660] & \phantom{<}.546 \\

    Block 2 vs.\ Block 1
    & $-$0.218 [$-$0.807, 0.372] & \phantom{<}.453
    & $-$0.121 [$-$0.774, 0.532] & \phantom{<}.706
    & $-$0.449 [$-$1.129, 0.231] & \phantom{<}.186 \\

    Block 3 vs.\ Block 1
    & $-$0.004 [$-$0.614, 0.607] & \phantom{<}.990
    & 0.227 [$-$0.467, 0.922] & \phantom{<}.505
    & $-$0.566 [$-$1.335, 0.202] & \phantom{<}.141 \\

    Run length (+1 warning)
    & 0.093 [$-$0.012, 0.197] & \phantom{<}.079
    & \textbf{0.082 [0.011, 0.153]} & \phantom{<}.025
    & $-$0.046 [$-$0.120, 0.028] & \phantom{<}.212 \\

    Prior tornadoes in block (+1)
    & 0.084 [$-$0.113, 0.281] & \phantom{<}.386
    & \textbf{0.145 [0.021, 0.269]} & \phantom{<}.024
    & $-$0.100 [$-$0.263, 0.063] & \phantom{<}.218 \\

    \addlinespace[2pt]
    \cmidrule(l{0pt}r{0pt}){1-7}
    \addlinespace[2pt]

    Joint test: modality
    & \multicolumn{2}{c}{$F(2,22)=0.82$, $p=.453$}
    & \multicolumn{2}{c}{$F(2,22)=0.10$, $p=.902$}
    & \multicolumn{2}{c}{$F(2,22)=0.19$, $p=.830$} \\

    Joint test: block position
    & \multicolumn{2}{c}{$F(2,22)=1.09$, $p=.352$}
    & \multicolumn{2}{c}{$F(2,22)=1.85$, $p=.180$}
    & \multicolumn{2}{c}{$F(2,22)=1.11$, $p=.347$} \\

    \bottomrule
  \end{tabular}

  \vspace{6pt}

  \begin{tabular}{@{}l rr rr rr@{}}
    \toprule
    \phd{7}{(b)\quad Rating after one warning and behavior on the following warning} \\
    \addlinespace[2pt]

    & \multicolumn{2}{c}{Time in shelter (s)}
    & \multicolumn{2}{c}{Shelter entry}
    & \multicolumn{2}{c}{Final-approach onset (s)} \\
    \cmidrule(lr){2-3}\cmidrule(lr){4-5}\cmidrule(lr){6-7}

    Rating on preceding trial
    & {$b$ [95\% CI]} & {$p$}
    & {OR [95\% CI]} & {$p$}
    & {$b$ [95\% CI]} & {$p$} \\
    \midrule

    Likelihood (+1 point)
    & \textbf{1.28 [0.60, 1.95]} & <.001
    & \textbf{1.18 [1.05, 1.31]} & \phantom{<}.006
    & $-$0.17 [$-$0.98, 0.64] & \phantom{<}.664 \\

    Intention (+1 point)
    & \textbf{1.50 [0.76, 2.24]} & <.001
    & \textbf{1.23 [1.06, 1.42]} & \phantom{<}.008
    & $-$0.11 [$-$0.83, 0.60] & \phantom{<}.742 \\

    Trust (+1 point)
    & \textbf{1.54 [0.82, 2.26]} & <.001
    & \textbf{1.20 [1.10, 1.33]} & <.001
    & $-$0.64 [$-$1.58, 0.30] & \phantom{<}.174 \\

    \bottomrule
  \end{tabular}
\end{table*}

\subsection{Effects of Warning Modality (RQ4)}
\label{sec:rq4}

Modality had no reliable overall effect on any sheltering outcome, response phase, or trial-level rating (all joint $p\geq.22$, Tables~\ref{tab:sheltering}--\ref{tab:subjective}), nor on fear or anxiety (both $p\geq.16$).
Final-approach onset was 1.88~s later for audio than for text warnings, but this difference was not reliable (95\% CI $[-1.40,5.15]$, $p=.25$).
Because tornado positions differed between modalities, we repeated the comparisons on the trial positions with identical hazard history, with a fixed effect for trial position, and between participants in the first block. None showed a reliable modality difference.
Change across repeated warnings did not differ by modality either: the interactions of modality with run length and with block position were not reliable for any sheltering outcome, response phase, or rating (all $p\geq.13$).
With 24 participants, these comparisons are imprecise and remain compatible with differences of a few seconds in either direction.

\subsection{Practice, Fatigue, and Simulator Sickness}
\label{sec:practice}

Speed while moving increased from 0.91~m/s in Block~1 to 1.01~m/s in Block~3 ($b=0.10$~m/s, 95\% CI $[0.03,0.17]$, $p=.008$). Approach speed changed in the same direction ($p=.08$).
Across participants, larger gains in movement speed were associated with larger increases in time in shelter ($r=.49$, $p=.016$) but not with earlier entry ($r=-.22$, $p=.29$).
For a participant whose speed did not change, the expected change from Block~1 to Block~3 was 3.0~s more time in shelter (95\% CI $[0.1,5.9]$) and entry 4.8~s earlier (95\% CI $[-9.0,-0.7]$).
Faster locomotion therefore accounts for part, but not all, of the behavioral change across blocks.

Overall SSQ scores were substantial, with means of 51, 68, and 65 after Blocks~1--3 (Friedman $p=.24$), and nausea differed across blocks ($p=.044$).
NASA-TLX scores did not change across blocks (48, 50, and 52, $p=.44$), and distance moved did not decrease, so we found no sign of fatigue.
Within participants, blocks with higher SSQ scores did not differ in fear, anxiety, time in shelter, or distance moved ($|r|\leq.23$, all $p\geq.12$), and fear and anxiety remained lower in later blocks after adjusting for SSQ scores (all $p\leq.010$).
However, blocks with higher SSQ scores did show lower mean trust ($r=-.33$, $p=.019$), so the lower trust in later blocks cannot be separated from growing discomfort. The decline within the first block occurred on a shorter time scale than these questionnaires resolve.

\subsection{Additional Measures and Robustness Checks}
\label{sec:robust}

The main behavioral findings were robust to alternative measurement choices.
Using experimenter shelter-entry records instead of position logs, or excluding trials with incomplete position logs, preserved the pattern of earlier and longer sheltering across blocks, as did alternative shelter boundaries.
With a Holm correction across the 14 primary tests, the differences between Block~3 and Block~1 in time in shelter and time to entry and the change in anxiety across blocks remained below .05.
The subjective results were also robust to alternative scoring choices.
Participants reported a high sense of presence (PQ total $M=99.2$, or 5.2 per item on the 7-point scale) and, after the first block, a mean fear rating of 4.5 on the 7-point scale.

\subsection{Summary of Results}
\label{sec:summary}

\begin{figure*}[t]
  \centering
  \includegraphics[width=0.7\textwidth]{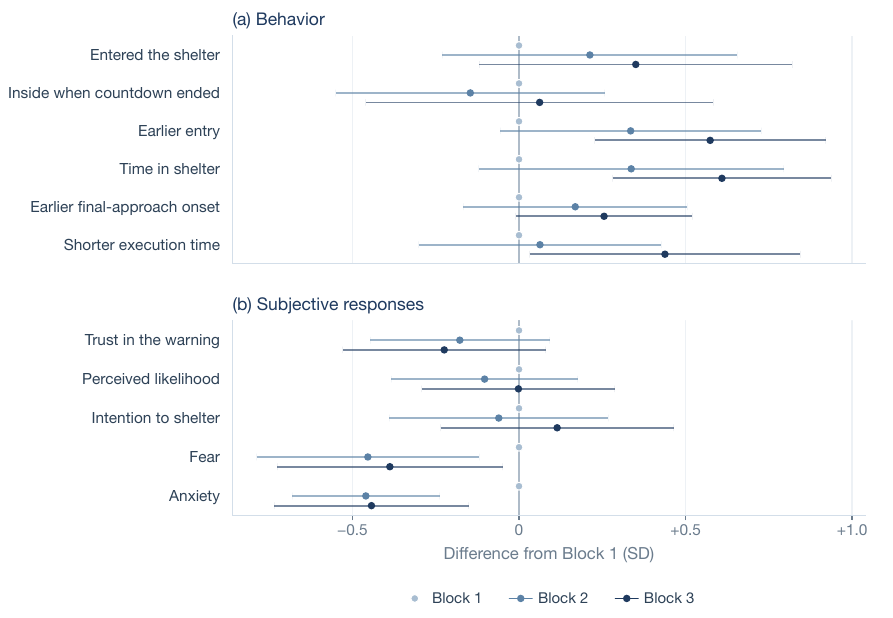}
  \caption{Difference of Blocks~2 and~3 from Block~1 in each response, compared with the decline that habituation would predict.
  Block~1 is shown at zero.
  Points and error bars show estimates with 95\% CIs in standard-deviation units, from the models in Tables~\ref{tab:sheltering}--\ref{tab:subjective} and, for shelter entry, being inside the shelter when the countdown ended, fear, and anxiety, from paired comparisons of participant means.
  Responses are oriented so that negative values are the predicted decline.
  Changes within blocks are shown in Figures~\ref{fig:sheltering} and~\ref{fig:appraisals}.
  The design cannot rule out low cost and reinforcement by tornadoes for shelter entry, practice for the timing measures, recalibration and later discomfort for trust, schedule learning for likelihood and intention, and exposure to the virtual storm for fear and anxiety.}
  \Description{A dot plot in two panels, behavior and subjective responses, with one row per response. Each row shows Block 1 at zero and the difference of Blocks 2 and 3 from Block 1 with 95 percent confidence intervals. Most behavioral estimates lie at or above zero, and one lies slightly below zero with an interval that includes zero. Fear and anxiety lie below zero, trust lies below zero with intervals that include zero, and likelihood and intention lie near zero.}
  \label{fig:habituation}
\end{figure*}

Figure~\ref{fig:habituation} summarizes how each response changed across the session.
Sheltering did not decline (RQ1): participants entered the shelter earlier and stayed longer in later blocks, but they were no more likely to enter it or to be inside it when the countdown ended.
Of the two phases, an earlier onset of the final approach was the more consistent change, while activity before the approach did not decrease and trials without any activity remained rare (RQ2).
Trust declined during the first block, fear and anxiety were lower after later blocks, and each rating was related to sheltering on the following warning (RQ3).
The three modalities differed reliably neither in these responses nor in how the responses changed (RQ4).

\section{Discussion}

\subsection{What the Results Do and Do Not Show About Habituation}
\label{sec:disc-habituation}

Habituation would have appeared as a decline in a response as warnings without a tornado accumulated (Table~\ref{tab:rqmap}, Figure~\ref{fig:habituation}).
No behavioral measure showed a reliable decline within runs of warnings without a tornado, across blocks, or across the first warnings of the session.
Across blocks, the change in sheltering was one of timing: participants were no more likely to enter the shelter or to be inside it when the countdown ended.
Measured against the response that the warnings requested, which was to take shelter, behavior therefore came closer to this benchmark in timing but not in frequency: participants did not enter the shelter after 31\% to 40\% of the warnings in each block, and fewer than half of the trials in each block ended with the participant inside it.
Had a tornado followed these warnings, participants outside the shelter would have been exposed, so the absence of a decline does not mean that protective behavior was adequate.

These results do not exclude habituation of sheltering, because learning acted in the opposite direction.
Habituation predicts a weaker response, whereas two forms of learning in this experiment predict a stronger or faster one.
The first is practice: participants became faster at moving through the house, which accounts for part of the behavioral change (Section~\ref{sec:practice}) and could have concealed a declining readiness to shelter.
The second is reinforcement: a tornado followed three of every 22 warnings, and sheltering increased after each tornado.
Sheltering also cost little, because participants had no competing activity and reaching the shelter took a few seconds of effort.
The design cannot separate these influences, so the earlier sheltering cannot be attributed to the repeated warnings themselves.
A behavioral decline may appear when sheltering interrupts a valued activity, when warnings are confirmed less often, or over days rather than minutes.

Three observations do not depend on this attribution.
First, sheltering showed no reliable decline across 57 warnings that were not followed by a tornado in this setting.
Second, trust declined within the first block while sheltering did not, so neither response could have been inferred from the other.
Third, within a block, a participant's ratings after one warning were related to sheltering on the following warning.

\subsection{Behavioral and Subjective Responses Diverged}
\label{sec:disc-divergence}

The decline that we did observe was in subjective responses, and it occurred early.
It is consistent with prior work showing that perceived warning accuracy and willingness to respond are related but different \citep{ripberger2015false,trainor2015tornadoes}, and with recent HCI findings that reported trust and behavioral reliance need not change together \citep{yang2024dice}.
The repeated record adds two observations: trust declined within the first block whereas sheltering did not decline, and the ratings nevertheless remained related to behavior.
Trust decreased across longer runs of warnings without a tornado mainly in the first block, whereas perceived tornado likelihood and intention to shelter increased with run length only in later blocks.
The decline in trust could be habituation of that response \citep{rankin2009habituation,peeke2012habituation}, or a recalibration of trust that started high. Our data cannot distinguish the two.
In later blocks, lower trust may also reflect growing discomfort (Section~\ref{sec:practice}).
The increase in perceived likelihood and intention is consistent with the \emph{law of small numbers} \citep{tversky1971belief}, although participants may simply have learned the fixed tornado pattern.
Fear and anxiety were lower after the second and third blocks than after the first, which is expected from repeated exposure to a feared virtual scene and need not concern warnings specifically \citep{powers2008virtual}. Fatigue and simulator sickness do not explain this decrease (Section~\ref{sec:practice}).
Protective behavior, trust, and risk perception changed in different directions and at different points in the session.

However, from one warning to the next, a participant who reported higher trust, likelihood, or intention than their own average for that block sheltered more often and for longer on the following warning.
Patterns consistent with both steps of the cry-wolf account therefore appeared, but their combined effect was small: even taken at face value, the difference of about 0.6 points in trust between Blocks~1 and~3 corresponds to roughly one second less time in shelter, whereas time in shelter increased by 4.8~s.
The low cost of sheltering may explain why behavior did not follow trust more closely: when the protective action costs almost nothing, a person who trusts a warning less still has little reason not to take it.
The divergence therefore shows that trust can decline without a decline in behavior when acting is cheap. It does not show that sheltering would be maintained if it interrupted a valued activity. Two observations would hold in such a setting because they do not depend on the level of sheltering: the early decline in trust and the relation between ratings and later sheltering.

\subsection{What the Movement Record Adds to Entry Time}
\label{sec:disc-movement}

Total time to entry does not show how that time was spent.
On trials with shelter entry, the final approach began on average 25~s after warning onset and took 9~s, so that 74\% of the mean time to entry elapsed before the final approach began.
This confirms, at the scale of a one-minute warning, the finding from evacuation research that pre-movement time dominates total response time \citep{kuligowski2013predicting,purser2001quantification}, even though the route here was short, known, and repeated dozens of times.
The repeated record suggests that this earlier period became shorter across blocks mainly because participants stood still for less time, not because they moved less (Section~\ref{sec:rq2}).
Total time to entry could not have distinguished this change from faster travel, which is the distinction needed to assess practice with locomotion.
Habituation would have predicted a later onset (Table~\ref{tab:rqmap}), so in this setting repeated warnings did not lengthen the time that participants stood still before acting.
The shorter time spent standing still may also reflect participants learning the task routine, which could have concealed habituation (Section~\ref{sec:disc-habituation}).
The trajectories also show that not entering the shelter did not mean doing nothing.
Participants who did not enter the shelter usually moved through the house or went outdoors, and outdoor movement also occurred before many shelter entries.
This pattern is consistent with prior warning research on \emph{milling}, in which people seek additional information or confirmation before taking protective action \citep{mileti1990communication,wood2018milling}.
The repeated record adds that this activity did not decrease across 57 warnings that were not followed by a tornado.
Because we did not ask participants why they went outdoors or record what they could perceive there, we cannot assume that every outdoor visit reflected confirmation of the situation.
Outdoor movement was less likely after participants had rated a tornado as more likely, was associated with later and less frequent shelter entry, and did not decline across blocks as exploration of a novel environment might.
These patterns are consistent with confirmation seeking, but also with exploration, which the open environment permitted, and with a lower sense of urgency.
We therefore describe this behavior as outdoor movement rather than as checking.

\subsection{Warning Modality}

The three warning modalities did not differ reliably, and neither did the way responses changed across repeated warnings.
Adding haptic feedback to text also did not produce a detectable change in behavior or ratings.
This is also consistent with prior HCI work showing that additional sensory cues in immersive environments do not necessarily improve behavioral response \citep{shaw2019heat}.
Because the vibration was designed mainly to make the storm more immersive, this result concerns added tactile cues during a warning and does not inform the design of haptic alerts on phones or watches.
However, this comparison is limited: the modalities differed in persistence and in additional cues as well as in sensory channel, each was paired with its own tornado schedule, and 24 participants yield wide confidence intervals.
Therefore, these results do not show that warning modality has no effect.

\subsection{Implications for Repeated-Warning Systems}

Our findings suggest that repeated-warning systems should not be evaluated using a single measure.
A decline in trust was not consistent with a decline in protective behavior, while changes in perceived likelihood and intention followed another pattern.
The timing of protective action also matters.
Decomposing a response indicates where a decline occurs and therefore which intervention applies.
In our study, most of the time before shelter entry lay before the final approach rather than in travel.
Across blocks, this period was also where the response changed most consistently (Section~\ref{sec:rq2}).
If habituation lengthens this period, interventions should act before movement begins, for example by varying the form of the alert \citep{anderson2015polymorphic,vance2017we} or by supplying the confirmation that people otherwise seek. If it slows travel or reduces shelter entry, access to shelter and the cost of sheltering are the relevant targets.
Finally, not reaching shelter should not be interpreted as no response.
Systems that evaluate warning effectiveness only by whether users complete the recommended action may therefore miss meaningful behavior that occurs before or instead of that action.

\section{Limitations and Future Work}
\label{sec:limitations}

Four research limitations still need to be addressed in future research.
First, several measures and analyses depend on how key variables were defined and calculated.
The shelter boundary was reconstructed from position traces rather than logged directly as a scene event, and the shelter region comprises the whole garage rather than the designated corner, although the main block effects were robust to alternative measurement choices.
Position logs and tornado timing were not saved for tornado trials.
In addition, because each trial lasted 60 seconds, earlier shelter entry mechanically allowed more time to be spent in shelter.
Given the number of outcomes and contrasts examined, individual $p$-values should therefore be interpreted cautiously rather than as familywise-error-controlled tests.
Second, the study design does not allow warning-history effects to be separated cleanly from learning and other changes over time.
Tornadoes occurred at fixed trial positions, so the later-block relationships between run length, perceived likelihood, and intention may reflect participants learning the tornado schedule.
Repeatedly asking participants about likelihood, intention, and trust may also have influenced how they attended to these judgments.
Future studies should randomize tornado timing, vary the underlying hazard probability, and better separate repeated warning exposure from repeated task practice.
Third, the modality comparison is confounded with presentation details and tornado schedules.
Finally, the experimental setting limits generalizability.
The final sample was small, predominantly men, and recruited from one university, and simulator sickness may have favored participants who could tolerate prolonged VR exposure.
The study also compressed 66 warnings into a three-hour session in which sheltering carried little cost and competed with no other activity, whereas real warning events unfold over much longer periods and under different consequences.
The absence of a behavioral decline, the divergence between behavioral and subjective responses, and the activity on trials without shelter entry may all depend on this setting.
Future work should examine repeated warnings over longer timescales, introduce meaningful response costs or competing tasks, recruit larger and more diverse samples, and collect complete movement trajectories for both tornado and non-tornado trials.

\section{Conclusion}

In this study, we investigated how protective behavior and subjective responses changed across repeated emergency warnings in a VR tornado scenario.
We collected continuous movement data and repeated self-reports from 24 participants across 66 warning trials, yielding 1,337 non-tornado trials for analysis.
Across the session, participants entered shelter earlier and spent more time in shelter, while fear and anxiety declined.
However, the probability of shelter entry did not increase reliably.
The movement data further showed that faster sheltering was most consistently related to an earlier start of the final approach, while trials without shelter entry usually still involved active movement through the environment.
In addition, the three warning modalities did not differ reliably.
Because sheltering was low-cost, practiced, and reinforced by the tornadoes that occurred, the design cannot separate habituation from learning, and these results do not rule out habituation of protective behavior under other conditions.
Three observations do not depend on that separation: sheltering showed no reliable decline across 57 unconfirmed warnings in this setting, trust declined within the first block while sheltering did not, and ratings remained related to sheltering on the following warning.
Based on these findings, we argue that repeated-warning systems should be evaluated using both behavioral and subjective measures, and that behavioral evaluation should consider how a response unfolds rather than only whether the recommended action is completed.

\bibliographystyle{ACM-Reference-Format}
\bibliography{references}

\end{document}